\pdfoutput=1
\documentclass[10pt,twocolumn,letterpaper]{article}

\usepackage[pagenumbers]{cvpr}

\usepackage[T1]{fontenc}

\usepackage{booktabs}
\usepackage{amsmath}
\usepackage{amssymb}
\usepackage{multirow}
\usepackage{colortbl}
\definecolor{oursbg}{RGB}{230,238,250}
\definecolor{bestbg}{RGB}{205,227,255}
\definecolor{secondbg}{RGB}{243,249,255}
\usepackage{xcolor}
\usepackage{tikz}
\usetikzlibrary{arrows.meta,positioning,fit,backgrounds}

\usepackage{fontawesome}
\usepackage{pifont}
\definecolor{modaudio}{HTML}{D45D1A}
\definecolor{modvideo}{HTML}{2E75B6}
\definecolor{markyes}{HTML}{1E9E4A}
\definecolor{markno}{HTML}{D32F2F}
\newcommand{\modA}{\makebox[1.1em][c]{\textcolor{modaudio}{\faVolumeUp}}}
\newcommand{\modV}{\makebox[1.1em][c]{\textcolor{modvideo}{\faVideoCamera}}}
\newcommand{\modAV}{\modA\kern-0.05em+\kern-0.05em\modV}

\newcommand{\std}[1]{\textsubscript{$\pm$#1}}

\usepackage{microtype}
\makeatletter
\renewcommand\paragraph{\@startsection{paragraph}{4}{\z@}{\z@}{-1em}{\normalfont\normalsize\bfseries}}
\makeatother

\definecolor{cvprblue}{rgb}{0.21,0.49,0.74}
\usepackage[pagebackref,breaklinks,colorlinks,allcolors=cvprblue]{hyperref}

\newlength{\logoheight}
\newlength{\logogap}
\newlength{\logoraise}
\newcommand{\affiliationlogos}{%
  \includegraphics[height=\logoheight]{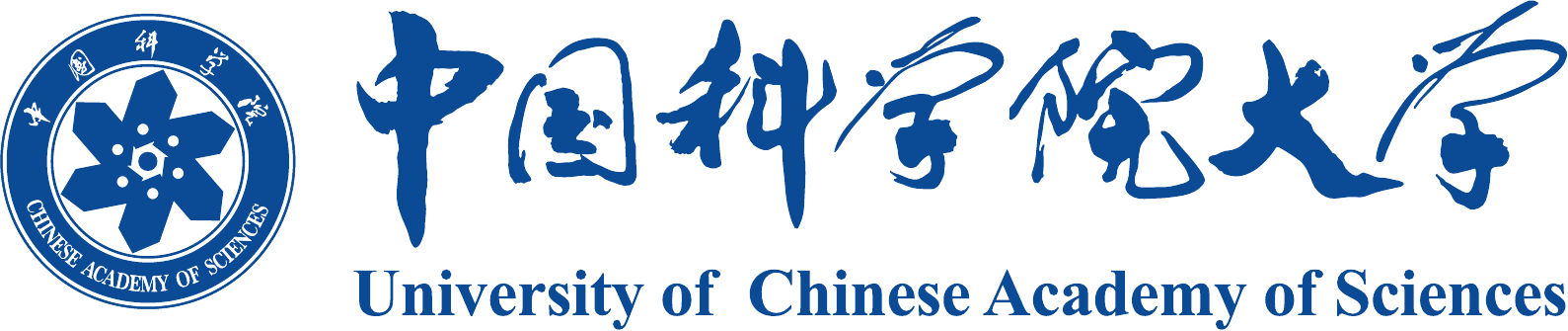}\hspace{\logogap}%
  \includegraphics[height=\logoheight]{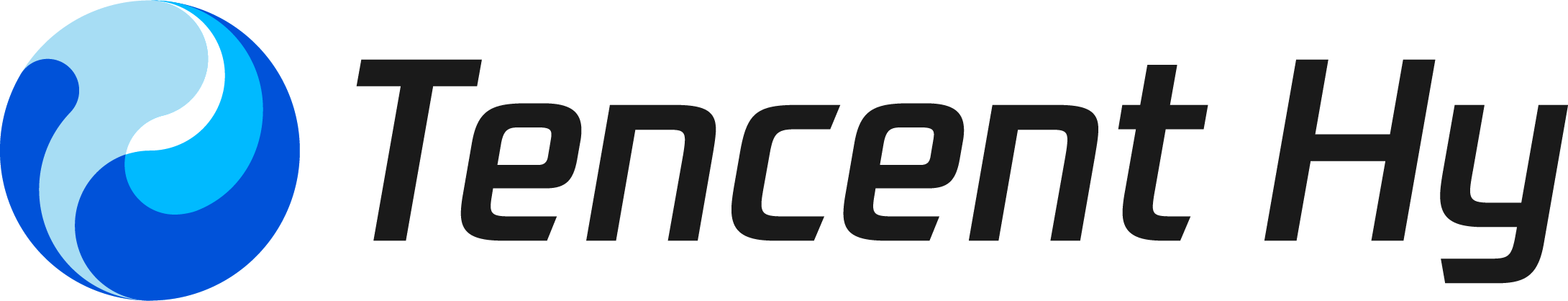}\hspace{\logogap}%
  \includegraphics[height=\logoheight]{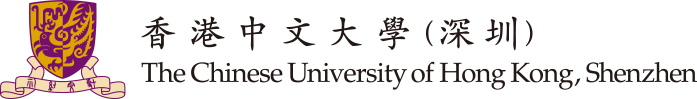}\hspace{\logogap}%
  \includegraphics[height=\logoheight]{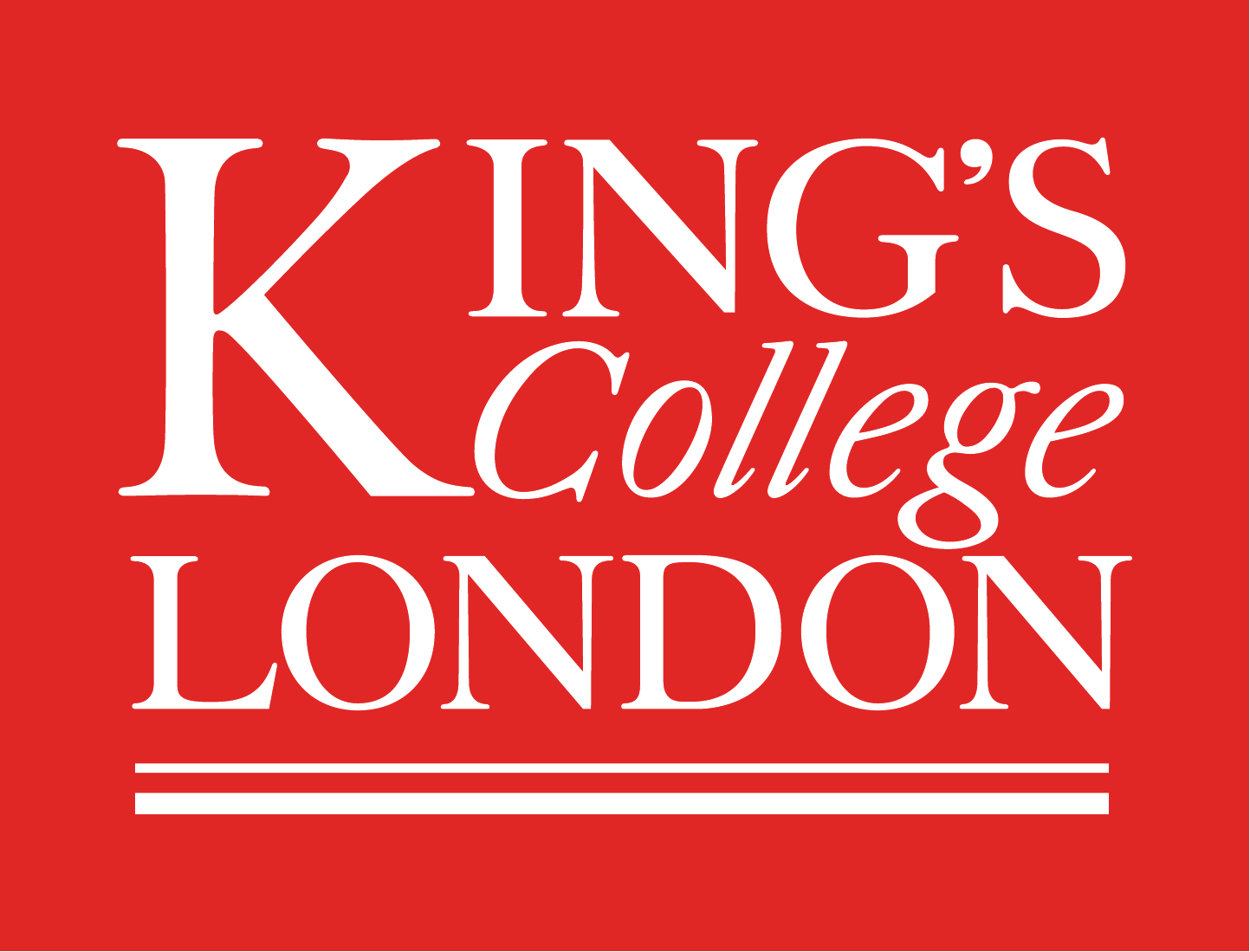}}

\makeatletter
\def\@maketitle{%
  \newpage
  \hbox to\textwidth{\hss\raisebox{\logoraise}[0pt][0pt]{\affiliationlogos}\hss}%
  \vskip 0.1in
  \begin{center}
    {\Large\bf \@title\par}
    \vspace*{12pt}%
    {\large
     \lineskip .5em
     \begin{tabular}[t]{c}
       \@author
     \end{tabular}\par}
    \vskip .5em
  \end{center}
}
\makeatother

\makeatletter
\def\abstract{%
   \iftoggle{cvprpagenumbers}{}{\thispagestyle{empty}}%
   \centerline{\large\bf Abstract}%
   \vspace*{6pt}\noindent%
   \it\ignorespaces%
}

\makeatother

\title{Which Sounds Should Be Seen?\\ Class-Conditional Audio-Visual Pre-Screening for Speech and Music Models}

\author{%
Ziyang Chen$^{1}$\quad
Taihui Wang$^{2}$\quad
Zihao Yi$^{3}$\quad
Yun Chen$^{4}$\quad
Jinzheng Zhao$^{2}$\\
Tong Lei$^{2}$\quad
Shan Yang$^{2}$\quad
Rilin Chen$^{2}$\quad
Min Huang$^{1}$\\[0.25em]
{\small $^{1}$University of the Chinese Academy of Sciences\qquad $^{2}$Tencent}\\
{\small $^{3}$The Chinese University of Hong Kong, Shenzhen\qquad $^{4}$King's College London, University of London}%
}

\begin{document}
\maketitle

\begin{abstract}
Pre-screening training data for speech and music generation models requires identifying and localizing four sound classes based on human vocalization and musicality: speech, vocals, instruments, and environmental sound (hereafter sound). Visual information can provide useful cues for this process, yet which sound classes benefit from it remains unclear. To investigate this question, we compare audio-only and audio-visual detection pathways on the same frozen audio-visual backbone. In this setting, we find that visual information benefits the detection of speech, vocals, and instruments, whereas the audio-only pathway performs better for sound overall. Further analysis reveals that sound sources are off-screen far more frequently than those of other classes. Crucially, incorporating visual information increases false positives in these clips. Motivated by these findings, we propose AVPick, a class-conditional audio-visual pre-screening model. AVPick employs two lightweight detection heads on a shared frozen backbone, using fused audio-visual features to predict speech, vocals, and instruments, and audio-only features to predict sound. The model produces frame-level multi-label predictions, allowing multiple co-occurring classes to be identified within each frame. We also release AudioSet-FrameGold, a human-annotated dataset supporting reproducible frame-level multi-label evaluation. Across two human-annotated test sets and AudioSet mapped to our four classes, AVPick achieves the best performance among all evaluated systems, including multimodal LLMs, audio-only detectors trained on the same task, and strongly supervised AudioSet detectors with label mapping.%
\ Project page: \url{https://avpick.github.io}.%
\end{abstract}

\section{Introduction}
\label{sec:intro}

\begin{figure}[t]
\centering
\includegraphics[width=\columnwidth]{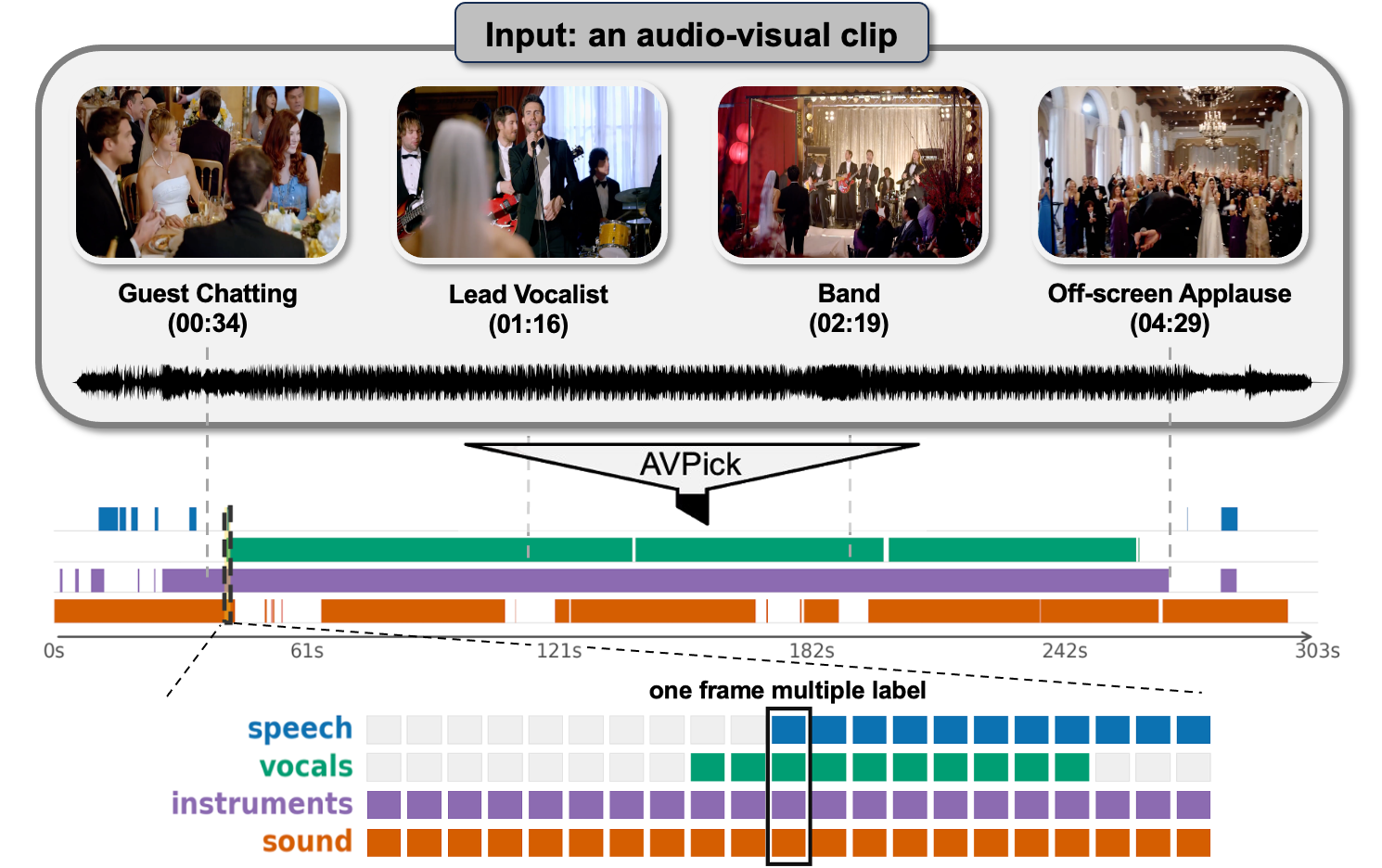}
\caption{\textbf{Frame-level audio-visual pre-screening.} AVPick maps an audio-visual clip to multi-label frame-level predictions over four classes (colored lanes).}
\label{fig:teaser}
\end{figure}

Pre-screening audio training data requires identifying what sounds are present and when they occur. For text-to-speech models such as Qwen3-TTS~\cite{hu2026qwen3tts}, pre-screening can select clean speech segments without background music or environmental sounds. For video generation models such as Seedance 2.0~\cite{bytedance2026seedance2}, it can select audio containing speech, music, and environmental sounds together; for music generation models such as Suno~\cite{casini2026suno}, it can select songs without unrelated dialogue or noise. To meet these different needs, we use human vocalization and musicality to define four classes: speech, vocals, instruments, and environmental sound (hereafter sound). Frame-level multi-label predictions show all classes present at each moment, helping select training segments for different models.

Visual information can provide useful cues for this process. Related tasks such as audio-visual event localization~\cite{tian2018ave}, weakly supervised video parsing~\cite{tian2020avvp}, and large-scale audio-visual pretraining~\cite{gong2023cavmae,shi2022avhubert,peav} show that fusion helps overall, and it is provably advantageous over unimodal learning in some settings~\cite{huang2021provably}. However, which sound classes benefit from visual information remains unclear. With the PE-AV backbone~\cite{peav}, we find that visual information benefits the detection of speech, vocals, and instruments, whereas the audio-only pathway performs better for sound overall. Further analysis reveals that sound sources are off-screen far more frequently than those of other classes. Crucially, incorporating visual information increases false positives in these clips.

Gradient rebalancing~\cite{peng2022ogm,wang2020hard,wu2022greedy} and class-aware alignment~\cite{ecmanet} regulate multimodal learning while retaining visual input for each class. Our findings instead motivate deciding whether vision should enter each class's prediction. We quantify its contribution by the per-class F1 difference between audio-only and fused inputs under matched architecture and capacity.

We therefore propose AVPick (Figure~\ref{fig:teaser}), which fixes each class's prediction pathway from these measurements before final training. Sound is predicted by a dedicated audio-only head, while speech, vocals, and instruments share an audio-visual head. Consequently, visual input cannot affect sound predictions during either training or inference. Both lightweight heads operate on one frozen audio-visual backbone. The model produces frame-level multi-label predictions, allowing multiple co-occurring classes to be identified within each frame. Our ablations show that head separation improves detection and that removing vision from the sound head brings further gains at matched capacity.

Our main contributions are threefold:
\begin{itemize}
\item We identify class-dependent benefits and failures of visual fusion in audio pre-screening. Controlled comparisons on frozen PE-AV show gains for speech, vocals, and instruments but reduced environmental sound detection overall. Source-visibility analysis reveals increased false positives on off-screen sound clips.
\item We propose AVPick, which converts measured per-class visual contributions into fixed audio-only or audio-visual prediction pathways. Two lightweight heads share a frozen backbone, preserving visual cues for speech, vocals, and instruments while predicting sound from audio alone.
\item We release AudioSet-FrameGold, a human-annotated benchmark for four-class, frame-level evaluation. AVPick achieves the best overall performance among evaluated systems on three test sets. We further show that its class-conditional multi-head architecture extends to fine-grained sound event detection with strong performance, supporting its applicability beyond four-class pre-screening.
\end{itemize}

\section{Related Work}
\label{sec:related}

\paragraph{Sound event detection and parsing.}
Sound event detection (SED) identifies sound events and estimates their onset and offset times in audio recordings~\cite{mesaros2021sed}. For audio-only detection, pre-training audio transformers such as ATST-F~\cite{li2024atst} and BEATs~\cite{beats2023} on AudioSet Strong improves frame-level performance~\cite{schmid2025pretrainedsed}. When video is also available, audio-visual event localization~\cite{tian2018ave} uses audio and visual cues for segment-level event detection. Audio-visual video parsing (AVVP)~\cite{tian2020avvp} further asks, from video-level supervision alone, when each event occurs and which modalities it appears in. Recent work models relationships between events to improve audio-visual event localization in untrimmed videos~\cite{esgnet}. Under weak supervision, other work uses time points where audio and visual predictions agree as anchors to guide event localization~\cite{zhou2026clasp}.

\paragraph{Audio-visual representations and routing.}
PE-AV~\cite{peav} learns audio-visual representations through large-scale contrastive learning. Zorro~\cite{zorro} uses modality-aware masking to partition a single backbone's representation into modality-specific and fused streams. AVMoE~\cite{avmoe} uses a learned router to weight unimodal and cross-modal adapter experts based on the input. Our method, AVPick, instead fixes the choice between audio-only and fused representations for each class before training, based on the measured visual contribution. This choice is applied at the detection head without a router.

\paragraph{Balanced multimodal learning.}
Joint multimodal training can underperform the best unimodal model~\cite{wang2020hard}. Optimization-based methods adjust the learning of each modality through gradient and prediction modulation~\cite{peng2022ogm,bml2024,pdmp2026}. In AVVP, E-CMANet~\cite{ecmanet} uses a class-aware loss to align audio and visual representations at reliable segment-class pairs. Other work addresses misalignment between audio and video. With frozen backbones, CAE-AV~\cite{caeav} enriches audio-visual features under off-screen sources and background clutter.

\paragraph{Benchmarks.}
AudioSet~\cite{gemmeke2017audioset} provides clip-level labels, and AudioSet Strong~\cite{hershey2021strong} provides event onset and offset annotations. Both use fine-grained event labels that require mapping to our four classes. To complement evaluation based on label mapping, we release AudioSet-FrameGold, a human-annotated frame-level benchmark built by re-annotating selected AudioSet clips under our four-class definitions.

\section{Method}
\label{sec:method}

\begin{figure*}[t]
\centering
\includegraphics[width=\textwidth]{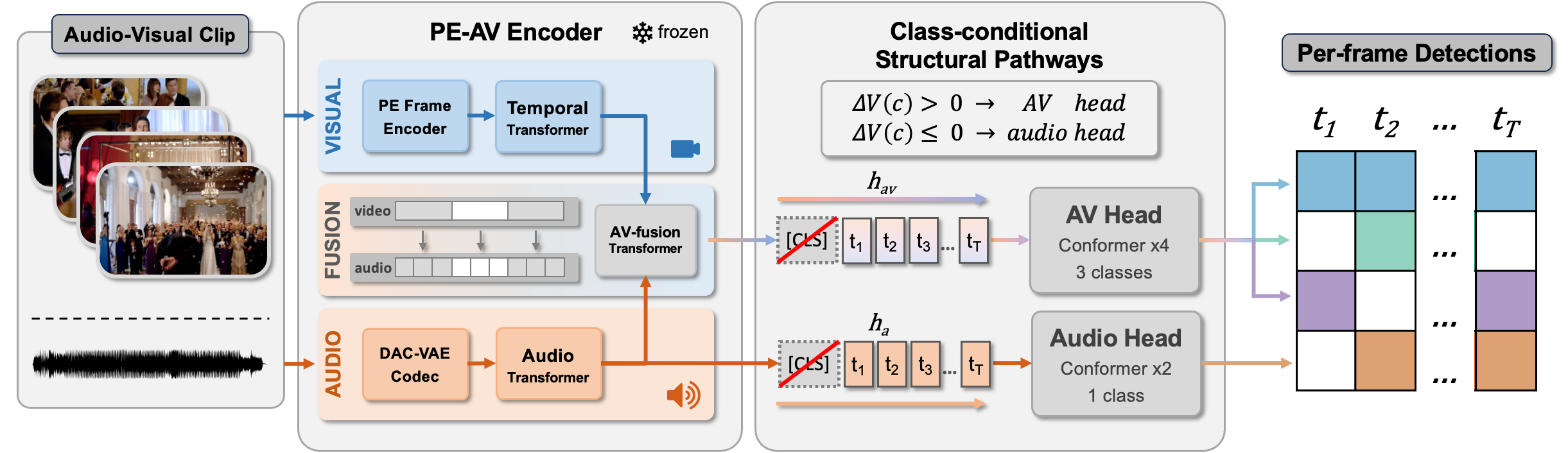}
\caption{\textbf{The AVPick architecture.} One dual forward pass through the frozen PE-AV backbone gives $h_a$ and $h_{av}$, with $\texttt{[CLS]}$ dropped and the per-frame tokens kept. The sign of $\Delta_V(c)$ routes each class before training, sound to $h_a$ and the rest to $h_{av}$.}
\label{fig:arch}
\end{figure*}

Figure~\ref{fig:arch} gives the overall design. A co-recorded clip enters a single frozen audio-visual backbone, and one dual forward pass returns an audio-only representation and a fused one on a shared frame grid. Two lightweight heads read them, and each class is scored by exactly one head. The head that scores a class is fixed before training by the sign of its measured visual contribution, defined in Sec.~\ref{sec:method:delta}.

\subsection{Problem Formulation}
\label{sec:method:formulation}
We address frame-level multi-label acoustic event detection for training data pre-screening. An input clip is a co-recorded pair $(a,v)$ of an audio waveform $a$ and a temporally aligned video stream $v$. We define a shared prediction grid with $T$ frames, indexed by $t\in\{1,\ldots,T\}$. The task is to learn a predictor
\begin{equation}
f_\theta:(a,v)\mapsto\hat{Y}\in[0,1]^{T\times C},
\label{eq:predictor}
\end{equation}
where $\theta$ denotes the trainable parameters of the two detection heads and $\hat{Y}$ is a matrix of frame-level scores. Its $T$ rows correspond to prediction frames and its $C=4$ columns correspond to event classes. Each entry lies in $[0,1]$ and indicates the predicted activity of a class at a given frame.

\begin{figure}[t]
\centering
\includegraphics[width=0.95\columnwidth]{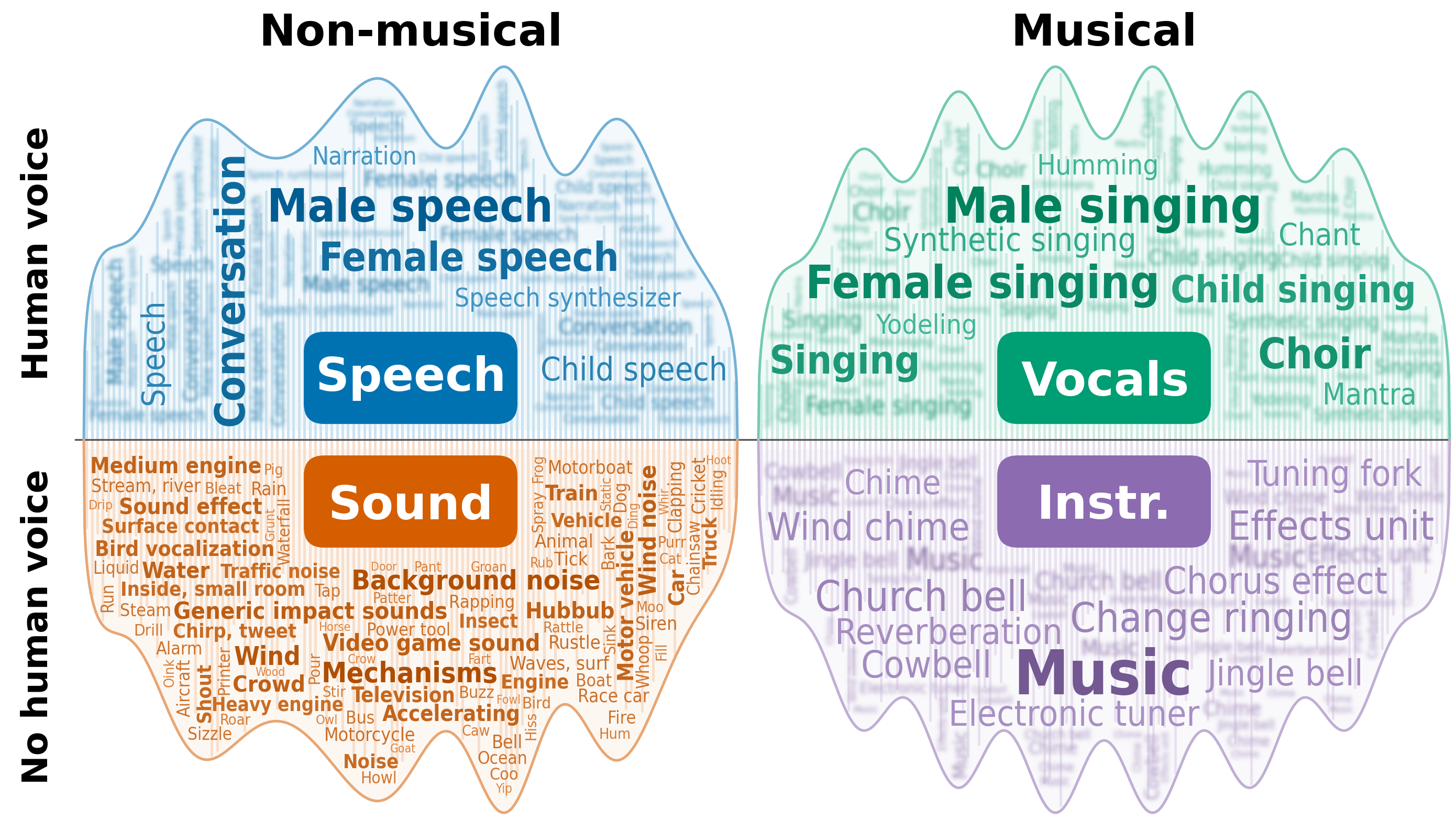}
\caption{\textbf{Four-class taxonomy.} Classes are grouped for training data pre-screening by human vocalization and musicality. Each quadrant shows one class and representative AudioSet labels mapped to it.}
\label{fig:taxonomy}
\end{figure}

The four classes are speech, vocals, instruments, and environmental sound (hereafter sound). Figure~\ref{fig:taxonomy} illustrates the grouping motivated by human vocalization and musicality, with examples from AudioSet. Sound is a residual class that covers any salient audible event outside the other three, and it stays disjoint from them at the event level, even though several classes can co-occur within one frame.

At frame $t$, the row vector $\hat{y}_t\in[0,1]^C$ contains the predicted scores for all classes. The corresponding ground-truth vector $y_t\in\{0,1\}^C$ indicates whether each class is active, with 1 denoting presence and 0 denoting absence. Multiple entries can be 1 simultaneously. For each class $c\in\{1,\ldots,C\}$, a threshold $\tau_c$ converts its prediction scores into binary detections. Unlike clip-level tagging, the task localizes events in time, and unlike single-label classification, it must resolve co-occurring events.

\subsection{Audio-Visual Backbone}
\label{sec:method:backbone}
We build on PE-AV~\cite{peav}, an audio-visual encoder pretrained on large-scale audio-visual correspondence. Throughout, the backbone is frozen. It encodes the two streams separately, the waveform through a DAC-VAE neural codec and an audio Transformer, the frames through a per-frame image encoder and a temporal Transformer. It then aligns video to the audio frame rate and fuses the two streams in an audio-visual Transformer. PE-AV was pretrained with a clip-level contrastive objective computed using a $\texttt{[CLS]}$ token that summarizes the clip. For frame-level detection, we discard this token and retain the per-frame token sequences.

A single dual forward pass exposes two real-valued feature matrices $h_a,h_{av}\in\mathbb{R}^{T\times d}$ on the shared prediction grid, where $T$ is the number of prediction frames and $d$ is the feature dimension. Each row contains the features for one frame. The first matrix, $h_a$, is the output of the audio sub-module. It depends only on the waveform and is independent of the visual input during both training and inference. The second, $h_{av}$, contains the fused audio-visual features. Each representation, together with the head that reads it, forms a pathway, and every class is assigned to exactly one pathway. We deploy no vision-only pathway, because audio is the indispensable signal for these events, so the only per-class choice is between $h_{av}$ and $h_a$. Vision-only detection enters later purely as a diagnostic, never as a deployed route.

\subsection{Per-Class Visual Contribution and Routing}
\label{sec:method:delta}

To measure the visual contribution to a class $c$, we give $c$ its own detection head and leave the remaining classes on the audio-visual head. The two detectors have the same architecture and capacity, differing only in whether this head reads the audio-visual representation $h_{av}$ or the audio-only representation $h_a$. We evaluate both on the same held-out development split using the same per-class thresholds (Appendix~D). The per-class visual contribution is defined as
\begin{equation}
\Delta_V(c)=\mathrm{F1}_{+V}(c)-\mathrm{F1}_{-V}(c),
\label{eq:deltav}
\end{equation}
where $\mathrm{F1}_{+V}(c)$ and $\mathrm{F1}_{-V}(c)$ denote the frame-level F1 scores for class $c$ when its head reads $h_{av}$ and $h_a$, respectively. A positive $\Delta_V(c)$ means that vision improves the frame-level F1 for class $c$, while a value at or below zero indicates no measured improvement.

For sound, the two detectors correspond to the capacity-matched control AV$_2$ and AVPick in Table~\ref{tab:deltav}. In our setting, the measurements favor the audio-only pathway for sound and the audio-visual pathway for speech, vocals, and instruments. Before training AVPick, we assign each class $c$ to the audio-only pathway if $\Delta_V(c)\leq0$, and to the audio-visual pathway otherwise. This assignment remains fixed during training and inference. Each class is predicted by its assigned head, without a routing decision at inference. This assignment is specific to the backbone and four-class task studied here. Visual fusion can still improve detection of on-screen environmental sound, as shown in Sec.~\ref{sec:exp:analysis}.

\subsection{Class-Conditional Structural Pathways}
\label{sec:method:arch}

AVPick realizes $f_\theta$ of Eq.~\ref{eq:predictor} with a single PE-AV backbone followed by two lightweight Conformer~\cite{conformer} heads. Let $g_a$ denote the audio detection head and $g_{av}$ the audio-visual detection head. We index speech, vocals, instruments, and sound by $c=1,2,3,4$, respectively. Each class is scored by its assigned head,
\begin{equation}
\hat{y}_{t,c}=
\begin{cases}
\sigma\!\left([g_{av}(h_{av})]_{t,c}\right), & c\in\{1,2,3\},\\[4pt]
\sigma\!\left([g_a(h_a)]_{t,1}\right), & c=4
\end{cases},
\label{eq:routing}
\end{equation}
where $\hat{y}_{t,c}$ is the predicted score for class $c$ at frame $t$, and $\sigma$ is the logistic sigmoid function. The outputs $g_{av}(h_{av})$ and $g_a(h_a)$ contain three logits and one logit per frame, respectively. The index $1$ in $[g_a(h_a)]_{t,1}$ refers to the audio head's only output, corresponding to sound. Each head consists of an input projection, a stack of Conformer blocks, and a linear classifier. The audio head uses 2 blocks and the audio-visual head uses 4.

The backbone is frozen, and only the two heads are trained by minimizing
\begin{equation}
L=\frac{1}{TC}\sum_{t=1}^{T}\sum_{c=1}^{C}\mathrm{BCE}(\hat{y}_{t,c},y_{t,c}),
\label{eq:loss}
\end{equation}
where $L$ is the training loss, $\mathrm{BCE}$ denotes binary cross-entropy, and $y_{t,c}$ is the binary ground-truth label for class $c$ at frame $t$. The loss is averaged over all $T$ frames and $C=4$ classes. Since each score $\hat{y}_{t,c}$ is produced by a single head (Eq.~\ref{eq:routing}), the gradient of its loss reaches only that head, so the two heads never compete for a shared output. The objective uses no auxiliary regularizer or class weighting. At inference, class $c$ is detected at frame $t$ when $\hat{y}_{t,c}\geq\tau_c$, where $\tau_c$ is the decision threshold for class $c$. The two heads contain $1.3\%$ as many parameters as the frozen backbone. Relative to a single audio-visual head, the additional sound branch accounts for $0.45\%$ of the backbone's parameter count. The dual forward also includes an additional audio sub-module pass to obtain $h_a$.

\section{Experiments}
\label{sec:exp}

\subsection{Experimental Setup}
\label{sec:exp:setup}

\paragraph{Benchmarks.}
We evaluate on three test sets using the four classes defined in Sec.~\ref{sec:method:formulation}. SV-Internal is our proprietary test set with human frame-level annotations. AudioSet-Mapped is the official AudioSet~\cite{gemmeke2017audioset} evaluation set with its temporally-strong labels~\cite{hershey2021strong} mapped to our four classes. It retains all clips without additional filtering, though it inherits noise from the original labels.

AudioSet-FrameGold is manually annotated under our task taxonomy. We first filter AudioSet evaluation clips using label and ontology information, then select acoustically complex clips while balancing class coverage. Selection does not use model predictions. Annotation is based primarily on audible events, with visual cues used to help identify sound sources. Visible but inaudible sources are not labeled. A separate reviewer independently re-annotates a random sample from each batch. Batches that fail the required frame-level agreement criterion are returned for re-annotation. Appendix~B provides dataset statistics, filtering rules, and the full annotation and quality-control protocol.

\paragraph{Baselines.}
We compare AVPick with multimodal LLMs and audio-only detectors (Table~\ref{tab:main}). The multimodal LLMs in Table~\ref{tab:crosstier} are prompted zero-shot to return time intervals for the four classes. We convert these intervals to frame-level labels for evaluation. The full prompt and parsing rules are in Appendix~A. FireRedVAD~\cite{fireredvad} covers speech, singing, and music, which we score as our speech, vocals, and instruments. We use the ATST-F~\cite{li2024atst} and BEATs~\cite{beats2023} checkpoints released by PretrainedSED~\cite{schmid2025pretrainedsed}, fine-tuned on AudioSet Strong~\cite{hershey2021strong}. We denote these versions by ATST-F$_{\text{strong}}$ and BEATs$_{\text{strong}}$. For each of our four classes, we take the maximum frame-level score over the fine-grained classes assigned to it by our label mapping. We also train three audio-only detectors on the BEATs~\cite{beats2023}, Dasheng~\cite{dasheng2024}, and PE-A~\cite{peav} encoders for the same four-class task.

\paragraph{Metrics.}
We report two main metrics. Frame-level F1~\cite{mesaros2021sed} combines precision and recall and is reported per class and macro-averaged over the four classes. Diarization error rate (DER)~\cite{ryant2019dihard} accounts for missed events, false alarms, and class confusions. Frame-level F1 covers all evaluation clips, whereas DER covers the clips included in each system's output. Additional metrics and detailed results are provided in the appendix.

\begin{table*}[t]
\centering
\caption{\textbf{Main results.} Per-class and macro F1 ($\uparrow$) and DER ($\downarrow$, \%) for multimodal LLMs, audio-only detectors, and AVPick on three test sets. F1 columns are macro, speech (Sp.), vocals (Voc.), instruments (Ins.), and sound (Snd.). Modality: \modA{} audio, \modV{} video. Multimodal LLMs return time intervals that are converted to the frame grid, and the other systems predict frame-level labels directly. BEATs$_{\text{strong}}$ and ATST-F$_{\text{strong}}$ are AudioSet Strong detectors whose $447$ outputs are mapped to our four classes. $^{\dagger}$Four-class references derived from AudioSet's fine-grained labels, the vocabulary the mapped detectors were trained on. $^{\ddagger}$FireRedVAD does not predict sound, which contributes zero to its macro F1 averaged over all four classes. Threshold settings follow Sec.~\ref{sec:exp:setup}.}
\label{tab:main}\label{tab:crosstier}\label{tab:encoders}
\scriptsize
\setlength{\tabcolsep}{2.2pt}
\begin{tabular}{@{}lccccccccccccccccccc@{}}
\toprule
\multicolumn{1}{@{}c}{\multirow{3}{*}[-3pt]{Model}} & \multirow{3}{*}[-3pt]{Modality} & \multicolumn{6}{c}{SV-Internal} & \multicolumn{6}{c}{AudioSet-Mapped$^{\dagger}$} & \multicolumn{6}{c}{AudioSet-FrameGold} \\
\cmidrule(lr){3-8} \cmidrule(lr){9-14} \cmidrule(lr){15-20}
 & & \multicolumn{5}{c}{\textbf{F1} ($\uparrow$)} & \textbf{DER} & \multicolumn{5}{c}{\textbf{F1} ($\uparrow$)} & \textbf{DER} & \multicolumn{5}{c}{\textbf{F1} ($\uparrow$)} & \textbf{DER} \\
\cmidrule(lr){3-7} \cmidrule(lr){8-8} \cmidrule(lr){9-13} \cmidrule(lr){14-14} \cmidrule(lr){15-19} \cmidrule(lr){20-20}
 & & Macro & Sp. & Voc. & Ins. & Snd. & ($\downarrow$,\,\%) & Macro & Sp. & Voc. & Ins. & Snd. & ($\downarrow$,\,\%) & Macro & Sp. & Voc. & Ins. & Snd. & ($\downarrow$,\,\%) \\
\midrule
\multicolumn{20}{@{}l}{\textit{Multimodal LLMs}} \\[2pt]
Gemini 3.1 Pro~\cite{gemini31pro} & \modAV & 0.759 & 0.769 & 0.776 & 0.892 & 0.600 & 37.01 & 0.717 & 0.636 & 0.596 & 0.840 & 0.796 & 34.51 & 0.738 & 0.742 & 0.752 & 0.872 & 0.588 & 32.97 \\
Gemini 3.5 Flash~\cite{gemini35flash} & \modAV & 0.367 & 0.320 & 0.205 & 0.572 & 0.370 & 67.40 & 0.313 & 0.181 & 0.089 & 0.361 & 0.623 & 53.44 & 0.346 & 0.217 & 0.197 & 0.480 & 0.492 & 46.07 \\
Qwen3-Omni-30B~\cite{qwen3omni} & \modAV & 0.448 & 0.654 & 0.554 & 0.266 & 0.320 & 61.55 & 0.574 & 0.474 & 0.486 & 0.631 & 0.705 & 40.44 & 0.562 & 0.537 & 0.637 & 0.638 & 0.435 & 51.11 \\
Qwen3.5-Omni-plus~\cite{qwen35omni} & \modAV & 0.769 & 0.752 & 0.781 & 0.894 & 0.651 & 32.20 & 0.707 & 0.642 & 0.590 & 0.856 & 0.742 & 32.69 & 0.720 & 0.760 & 0.773 & 0.887 & 0.462 & 32.19 \\
Seed-lite~\cite{seedlite} & \modAV & 0.362 & 0.607 & 0.178 & 0.056 & 0.609 & 41.87 & 0.465 & 0.342 & 0.369 & 0.411 & 0.737 & 45.49 & 0.467 & 0.419 & 0.510 & 0.395 & 0.546 & 49.21 \\
\midrule
\multicolumn{20}{@{}l}{\textit{Audio-only detectors}} \\[2pt]
FireRedVAD$^{\ddagger}$~\cite{fireredvad} & \modA & 0.656 & 0.876 & 0.806 & 0.944 & 0.000 & 30.74 & 0.507 & 0.640 & 0.557 & 0.830 & 0.000 & 51.32 & 0.625 & 0.785 & 0.765 & 0.948 & 0.000 & 30.37 \\
BEATs~\cite{beats2023} & \modA & 0.859 & 0.907 & 0.811 & 0.944 & 0.776 & 18.31 & 0.802 & 0.780 & 0.702 & 0.861 & 0.864 & 27.78 & 0.860 & 0.877 & 0.840 & 0.945 & 0.779 & \multicolumn{1}{>{\columncolor{secondbg}[\tabcolsep][0pt]}c@{}}{18.49} \\
Dasheng~\cite{dasheng2024} & \modA & 0.844 & 0.908 & 0.813 & 0.920 & 0.736 & 19.91 & 0.771 & 0.772 & 0.686 & 0.787 & 0.840 & 30.26 & 0.829 & 0.870 & 0.809 & 0.931 & 0.707 & 20.85 \\
PE-A~\cite{peav} & \modA & \multicolumn{1}{>{\columncolor{secondbg}[0pt][\tabcolsep]}c}{0.888} & 0.915 & 0.853 & \cellcolor{secondbg}0.983 & \cellcolor{secondbg}0.800 & \cellcolor{secondbg}17.10 & 0.837 & \cellcolor{bestbg}\textbf{0.840} & 0.688 & 0.926 & \cellcolor{secondbg}0.894 & \cellcolor{secondbg}25.18 & \cellcolor{secondbg}0.875 & \cellcolor{secondbg}0.904 & 0.839 & 0.961 & \cellcolor{secondbg}0.797 & 19.16 \\
BEATs$_{\text{strong}}$~\cite{schmid2025pretrainedsed} & \modA & 0.881 & 0.921 & \cellcolor{secondbg}0.901 & 0.971 & 0.729 & 20.99 & 0.844 & 0.828 & \cellcolor{bestbg}\textbf{0.734} & 0.932 & 0.880 & 28.50 & 0.866 & 0.895 & \cellcolor{secondbg}0.864 & \cellcolor{secondbg}0.966 & 0.740 & 22.17 \\
ATST-F$_{\text{strong}}$~\cite{schmid2025pretrainedsed} & \modA & 0.885 & \cellcolor{secondbg}0.923 & \cellcolor{bestbg}\textbf{0.904} & 0.976 & 0.736 & 20.21 & \cellcolor{secondbg}0.845 & 0.828 & \cellcolor{secondbg}0.728 & \cellcolor{bestbg}\textbf{0.935} & 0.887 & 27.21 & 0.866 & 0.895 & 0.857 & 0.963 & 0.749 & 21.40 \\
\midrule
\textbf{AVPick (ours)} & \modAV & \multicolumn{1}{>{\columncolor{bestbg}[0pt][\tabcolsep]}c}{\textbf{0.910}} & \cellcolor{bestbg}\textbf{0.924} & 0.892 & \cellcolor{bestbg}\textbf{0.984} & \cellcolor{bestbg}\textbf{0.840} & \cellcolor{bestbg}\textbf{13.57} & \cellcolor{bestbg}\textbf{0.849} & \cellcolor{secondbg}0.838 & 0.724 & \cellcolor{secondbg}0.934 & \cellcolor{bestbg}\textbf{0.900} & \cellcolor{bestbg}\textbf{22.83} & \cellcolor{bestbg}\textbf{0.900} & \cellcolor{bestbg}\textbf{0.911} & \cellcolor{bestbg}\textbf{0.877} & \cellcolor{bestbg}\textbf{0.968} & \cellcolor{bestbg}\textbf{0.844} & \multicolumn{1}{>{\columncolor{bestbg}[\tabcolsep][0pt]}c@{}}{\textbf{14.03}} \\
\bottomrule
\end{tabular}
\end{table*}

\paragraph{Implementation and thresholds.}
AVPick's heads are trained on audio-visual clips from an internal corpus and from public AudioSet material. The training and evaluation clips do not overlap. The PE-AV backbone remains frozen, and only the two Conformer heads are trained. Full hyperparameters are in Appendix~D. AVPick uses per-class thresholds selected once on a held-out development split and kept fixed across all three test sets. For the mapped detectors, per-class thresholds are selected separately for each model on the development split described in Appendix~H and then kept fixed across the test sets. AVPick results in Tables~\ref{tab:main} and~\ref{tab:deltav} are means over five training seeds, the same seeds used for the ablation configurations. For the routing ablations in Appendix~E, each configuration is trained with five random seeds that vary head initialization and data ordering. Appendix~E reports the mean and standard deviation across seeds, together with paired significance tests on each test set.

\subsection{Main Results}
\label{sec:exp:main}

\paragraph{Multimodal LLMs.}
Table~\ref{tab:crosstier} compares AVPick with multimodal LLMs on the three test sets. Among these systems, AVPick achieves the highest per-class and macro F1 on all three test sets. On SV-Internal, its macro F1 is $0.910$, versus $0.769$ for the strongest multimodal LLM (Qwen3.5-Omni-plus). On AudioSet-Mapped and AudioSet-FrameGold, it exceeds the strongest multimodal LLM on each set by $13.2$ and $16.2$ F1 points. AVPick also achieves the lowest DER on all three test sets.

\paragraph{Audio-only detectors.}
Table~\ref{tab:encoders} compares AVPick with audio-only detectors. FireRedVAD does not predict sound, so this class contributes zero to its four-class macro F1. AVPick also achieves higher F1 for each of the three classes covered by FireRedVAD on all three test sets. We further compare AVPick with the four-class detectors built on BEATs~\cite{beats2023}, Dasheng~\cite{dasheng2024}, and PE-A~\cite{peav}. All three use Conformer detection heads and are trained on the same four-class data. On SV-Internal, AVPick achieves a macro F1 of $0.910$, compared with $0.859$ for BEATs, $0.844$ for Dasheng, and $0.888$ for PE-A. AVPick also exceeds BEATs and Dasheng in macro F1 and per-class F1 on AudioSet-Mapped and AudioSet-FrameGold (Appendix~G).

We also compare AVPick with ATST-F$_{\text{strong}}$ and BEATs$_{\text{strong}}$ after mapping their predictions to our four classes (Table~\ref{tab:encoders}). AVPick achieves the highest macro F1 among these detectors on all three test sets. It exceeds the two mapped detectors by $2.5$--$2.9$ F1 points on SV-Internal and $3.4$ points on AudioSet-FrameGold. On these two test sets, the largest gains are in sound, where the mapped detectors achieve F1 scores of $0.73$--$0.75$, compared with $0.84$--$0.85$ for AVPick. On AudioSet-Mapped, AVPick reaches $0.849$ macro F1, compared with $0.845$ for ATST-F$_{\text{strong}}$ and $0.844$ for BEATs$_{\text{strong}}$. AVPick also achieves the lowest DER in Table~\ref{tab:encoders} on all three test sets. The threshold-free comparison in Appendix~H also shows higher mean frame-level average precision (AP) for AVPick than for both mapped detectors on all three test sets.

\begin{table}[t]
    \centering
    \caption{\textbf{Ablation of input routing and head separation.} Per-class and macro F1 ($\uparrow$) and DER ($\downarrow$, \%) on SV-Internal, reported as mean $\pm$ standard deviation across seeds. AV$_2$ has the same architecture and capacity as AVPick, but both heads read $h_{av}$.}
    \label{tab:deltav}
    \fontsize{6.5}{7.5}\selectfont
    \setlength{\tabcolsep}{1pt}
    \begin{tabular}{@{}lcccccc@{}}
    \toprule
    \multicolumn{1}{@{}c}{\multirow{2}{*}[-2pt]{Config.}} & \multicolumn{5}{c}{\textbf{F1} ($\uparrow$)} & \textbf{DER} \\
    \cmidrule(lr){2-6} \cmidrule(l){7-7}
     & macro & speech & vocals & instr. & sound & ($\downarrow$,\,\%) \\
    \midrule
    Vision-only        & 0.672\std{0.0035} & 0.676\std{0.0116} & 0.511\std{0.0088} & 0.867\std{0.0037} & 0.631\std{0.0102} & 45.38\std{1.89} \\
    Audio $h_a$        & 0.884\std{0.0012} & 0.912\std{0.0008} & 0.855\std{0.0027} & 0.980\std{0.0016} & 0.789\std{0.0063} & 17.61\std{0.19} \\
    AV $h_{av}$        & 0.884\std{0.0009} & 0.912\std{0.0020} & 0.852\std{0.0043} & 0.973\std{0.0020} & 0.799\std{0.0058} & 17.45\std{0.10} \\
    AV$_2$  & \multicolumn{1}{>{\columncolor{secondbg}[0pt][\tabcolsep]}c}{0.902\std{0.0002}} & \cellcolor{secondbg}0.921\std{0.0001} & \cellcolor{secondbg}0.885\std{0.0003} & \cellcolor{secondbg}0.983\std{0.0001} & \cellcolor{secondbg}0.820\std{0.0004} & \multicolumn{1}{>{\columncolor{secondbg}[\tabcolsep][0pt]}c@{}}{14.94\std{0.04}} \\
    \midrule
    \textbf{AVPick} & \multicolumn{1}{>{\columncolor{bestbg}[0pt][\tabcolsep]}c}{\textbf{0.910}\std{0.0003}} & \cellcolor{bestbg}\textbf{0.924}\std{0.0006} & \cellcolor{bestbg}\textbf{0.892}\std{0.0019} & \cellcolor{bestbg}\textbf{0.984}\std{0.0004} & \cellcolor{bestbg}\textbf{0.840}\std{0.0022} & \multicolumn{1}{>{\columncolor{bestbg}[\tabcolsep][0pt]}c@{}}{\textbf{13.57}\std{0.11}} \\
    \bottomrule
    \end{tabular}
    \end{table}

\begin{table}[t]
\centering
\caption{\textbf{Per-class input swap.} Per-class F1 ($\uparrow$) on SV-Internal for the controlled comparisons of Figure~\ref{fig:visual_contribution}. In each pair, only the dedicated head of the target class changes its input, reading $h_{av}$ (\modAV) or $h_a$ (\modA), and the target class is shown in bold. The remaining head reads $h_{av}$ in setting A and $h_a$ in setting B.}
\label{tab:visual_contribution}
\fontsize{6.5}{7.5}\selectfont
\setlength{\tabcolsep}{2.6pt}
\begin{tabular}{@{}ccccccccc@{}}
\toprule
\multirow{2}{*}[-2pt]{Setting} & \multirow{2}{*}[-2pt]{Target} & \multicolumn{2}{c}{Input} & \multicolumn{5}{c}{\textbf{F1} ($\uparrow$)} \\
\cmidrule(lr){3-4}\cmidrule(l){5-9}
 & & target head & other head & speech & vocals & instr. & sound & macro \\
\midrule
\multirow{8}{*}{A} & \multirow{2}{*}{speech} & \modAV & \multirow{8}{*}{\modAV} & \cellcolor{bestbg}\textbf{0.9184} & 0.8764 & 0.9839 & 0.8128 & 0.8979 \\
 &  & \modA &  & \textbf{0.9117} & 0.8767 & 0.9839 & 0.8127 & 0.8963 \\
\cmidrule(lr){2-3}\cmidrule(l){5-9}
 & \multirow{2}{*}{vocals} & \modAV &  & 0.9260 & \cellcolor{bestbg}\textbf{0.8926} & 0.9846 & 0.8072 & 0.9026 \\
 &  & \modA &  & 0.9263 & \textbf{0.8761} & 0.9847 & 0.8064 & 0.8984 \\
\cmidrule(lr){2-3}\cmidrule(l){5-9}
 & \multirow{2}{*}{instruments} & \modAV &  & 0.9258 & 0.8769 & \cellcolor{bestbg}\textbf{0.9841} & 0.8242 & 0.9028 \\
 &  & \modA &  & 0.9262 & 0.8771 & \textbf{0.9799} & 0.8238 & 0.9018 \\
\cmidrule(lr){2-3}\cmidrule(l){5-9}
 & \multirow{2}{*}{sound} & \modAV &  & 0.9214 & 0.8843 & 0.9831 & \textbf{0.8203} & 0.9023 \\
 &  & \modA &  & 0.9251 & 0.8911 & 0.9836 & \cellcolor{bestbg}\textbf{0.8409} & 0.9102 \\
\midrule
\multirow{8}{*}{B} & \multirow{2}{*}{speech} & \modAV & \multirow{8}{*}{\modA} & \cellcolor{bestbg}\textbf{0.9249} & 0.8799 & 0.9800 & 0.7968 & 0.8954 \\
 &  & \modA &  & \textbf{0.9125} & 0.8730 & 0.9802 & 0.7983 & 0.8910 \\
\cmidrule(lr){2-3}\cmidrule(l){5-9}
 & \multirow{2}{*}{vocals} & \modAV &  & 0.9195 & \cellcolor{bestbg}\textbf{0.8890} & 0.9802 & 0.8030 & 0.8979 \\
 &  & \modA &  & 0.9198 & \textbf{0.8754} & 0.9807 & 0.8031 & 0.8948 \\
\cmidrule(lr){2-3}\cmidrule(l){5-9}
 & \multirow{2}{*}{instruments} & \modAV &  & 0.9184 & 0.8769 & \cellcolor{bestbg}\textbf{0.9844} & 0.8018 & 0.8954 \\
 &  & \modA &  & 0.9180 & 0.8775 & \textbf{0.9804} & 0.8015 & 0.8944 \\
\cmidrule(lr){2-3}\cmidrule(l){5-9}
 & \multirow{2}{*}{sound} & \modAV &  & 0.9188 & 0.8737 & 0.9804 & \textbf{0.7769} & 0.8875 \\
 &  & \modA &  & 0.9181 & 0.8753 & 0.9802 & \cellcolor{bestbg}\textbf{0.7981} & 0.8929 \\
\bottomrule
\end{tabular}
\end{table}

\begin{figure}[t]
\centering
\includegraphics[width=\columnwidth]{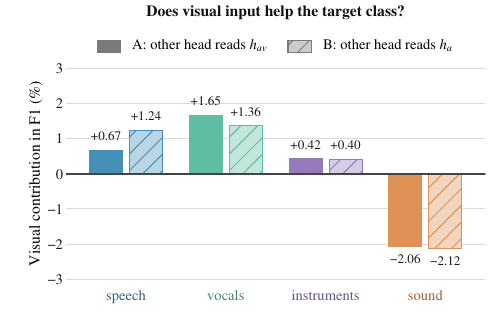}
\caption{\textbf{Per-class visual contribution on SV-Internal.} F1 is expressed in percent, and bars show percentage-point differences between audio-visual and audio-only inputs to the target head. The remaining head reads $h_{av}$ in setting A and $h_a$ in setting B.}
\label{fig:visual_contribution}
\end{figure}

\begin{figure}[!tb]
\centering
\includegraphics[width=\columnwidth]{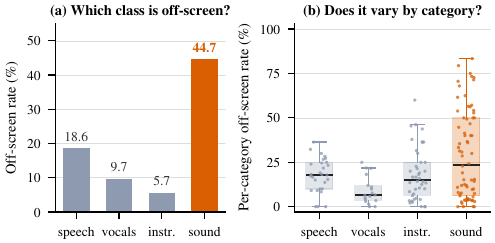}
\caption{\textbf{Human-annotated off-screen rates for our four classes on AudioSet-Strict.} (a) Off-screen rate among clips containing each class. (b) Distribution of per-category off-screen rates.}
\label{fig:offscreen}
\end{figure}

\subsection{Ablation Studies}
\label{sec:exp:analysis}

\paragraph{Single-route baselines.}
We compare AVPick with three single-route configurations on SV-Internal. Each uses a single detection head to predict all four classes from vision-only features, audio-only features $h_a$, or fused audio-visual features $h_{av}$. Table~\ref{tab:deltav} reports means and standard deviations, with five random seeds for each baseline. The vision-only configuration achieves a mean macro F1 of $0.672$, whereas both the audio-only and audio-visual configurations achieve $0.884$. These results show that simply adding visual information to a shared detection head provides no gain in the reported macro F1. AVPick reaches $0.910$, motivating a closer examination of how head separation and class-conditional modality selection contribute to this improvement.

\begin{figure*}[t]
\centering
\includegraphics[width=\textwidth]{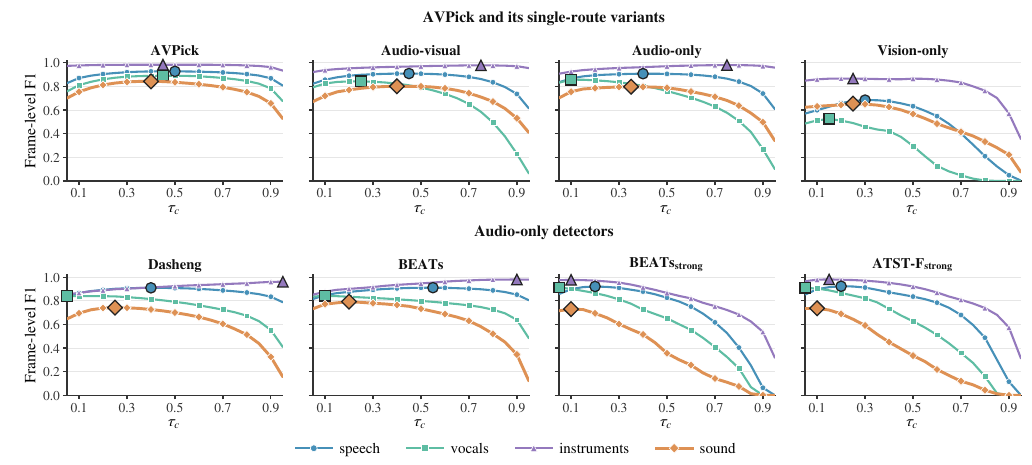}
\caption{\textbf{Threshold robustness of AVPick.} Per-class F1 vs.\ the decision threshold $\tau_c$ on SV-Internal. Top: AVPick and its three single-route configurations. Bottom: the four audio-only detectors of Table~\ref{tab:encoders}. All eight are scored on the same frames, and enlarged markers give each class's F1-optimal threshold.}
\label{fig:thresh}
\end{figure*}

\paragraph{Per-class routing.}
\label{sec:exp:deltav}
AV$_2$ has the same two-head architecture and capacity as AVPick, but both heads read the fused representation $h_{av}$. Compared with the single-head audio-visual configuration, separating sound into its own head improves macro F1 from $0.884$ to $0.902$ and sound F1 from $0.799$ to $0.820$. The other three classes also improve, demonstrating the benefit of the two-head configuration. AVPick further switches the sound head to audio-only features while retaining fused audio-visual features for speech, vocals, and instruments. At matched capacity, this raises macro F1 to $0.910$ and sound F1 to $0.840$, supporting class-specific modality selection. The gains over AV$_2$ also hold on AudioSet-FrameGold, reaching $1.1$ points in macro F1 and $3.5$ points in sound F1. Full results are provided in Appendix~E.

\paragraph{Per-class visual contribution.}
\label{sec:exp:visual_contribution}
We further validate the class assignments on SV-Internal through controlled per-class comparisons. In setting A, the head for the other three classes reads $h_{av}$. In setting B, it reads $h_a$. Within each setting, we compare two detectors with the same two-head architecture, differing only in whether the target class's dedicated head reads $h_{av}$ or $h_a$. Table~\ref{tab:visual_contribution} reports per-class and macro F1 for each detector. Figure~\ref{fig:visual_contribution} summarizes the corresponding visual contributions $\Delta_V(c)$, computed using Eq.~\ref{eq:deltav}. Visual fusion improves F1 for speech, vocals, and instruments but reduces F1 for sound in both settings. Together, the structural ablations and per-class comparisons support AVPick's combination of visual information, head separation, and class-specific modality pathways.

\paragraph{Off-screen sound analysis.}
\label{sec:exp:offscreen}
The vision-only configuration achieves a mean sound F1 of $0.631$ on SV-Internal. We therefore examine how source visibility relates to the contribution of visual information. We manually annotate source visibility on AudioSet-Strict, the filtered AudioSet subset from which AudioSet-FrameGold was selected. This subset excludes clips with unreliable or ambiguous labels, including scene labels that do not identify specific sound events. For each class present in a clip, annotators mark whether its sound source is visible during the labeled event, following the protocol and quality control in Appendix~B. Figure~\ref{fig:offscreen} shows off-screen rates of $44.7\%$ for sound and $5.7$--$18.6\%$ for the other classes, each computed over clips containing the corresponding class.

We compare AV$_2$ and AVPick separately on the on-screen and off-screen subsets of AudioSet-Strict (Table~\ref{tab:onoff}). The two models share the same architecture and differ only in the input to the sound head. AV$_2$ achieves higher sound F1 than AVPick on on-screen clips ($+4.9$ points), but lower F1 on off-screen clips ($-13.1$ points). On off-screen clips, AV$_2$ retains $97.7\%$ recall, but its precision is $27.4\%$, compared with $42.9\%$ for AVPick. This high recall and low precision indicate that false positives are a key limitation of visual fusion on off-screen clips. These results clarify the trade-off of the fixed sound pathway: audio-only detection performs better on off-screen clips, while visual fusion remains useful when the source is visible.

\begin{table}[t]
\centering
\caption{\textbf{On-screen vs.\ off-screen sound.} Frame-level sound F1 ($\uparrow$, \%) on AudioSet-Strict, grouped by human-annotated source visibility.}
\label{tab:onoff}
\footnotesize
\setlength{\tabcolsep}{8pt}
\begin{tabular}{@{}lcc@{}}
\toprule
\multicolumn{1}{@{}c}{Model} & On-screen & Off-screen \\
\midrule
AV$_2$ & 94.0 & 42.8 \\
AVPick & 89.1 & 55.9 \\
\midrule
\multicolumn{1}{@{}c}{$\Delta$} & $+4.9$ & $-13.1$ \\
\bottomrule
\end{tabular}
\end{table}

\paragraph{Threshold robustness.}
\label{sec:exp:thresh}
Figure~\ref{fig:thresh} shows per-class F1 across decision thresholds on SV-Internal for AVPick, three single-route configurations, and four audio-only detectors from Table~\ref{tab:encoders}. Markers indicate the threshold that maximizes F1 for each class. The main results use the fixed thresholds described in Sec.~\ref{sec:exp:setup}. For AVPick, each class's F1 drops by less than $0.01$ when the threshold varies within $\pm 0.10$ of its F1-optimal value. In the audio-only and audio-visual single-route configurations, vocals F1 drops more sharply as the threshold moves away from its best value. For each class, we identify the threshold range where F1 drops by no more than $0.01$ from its highest value. The average width across classes is $0.41$ for AVPick, compared with $0.09$--$0.21$ for the four audio-only detectors. AVPick therefore maintains high F1 over a wider range of thresholds, reducing the need for precise threshold tuning.

\subsection{Routing Analysis}
\label{sec:exp:routing}

A natural alternative to fixed routing is to let the model learn how to combine the two representations. Beyond the four-class task, we also ask whether measured visual contributions can guide pathway selection for finer event classes.

\paragraph{Learned routing.}
\label{sec:exp:learned}
We give both detection heads the concatenated features $[h_a; h_{av}]$ and let training determine their use. Both variants start from the same intermediate checkpoint and use the same fine-tuning settings (Appendix~I). Table~\ref{tab:learned} shows that learned and fixed routing achieve nearly identical macro F1 on both test sets. However, the learned variant adds $0.52$M parameters and requires larger input projections in both heads. Fixed routing achieves comparable macro F1 and higher sound F1 on both test sets, with fewer parameters and less computation in the detection heads, supporting the fixed pathways used in AVPick.

\begin{table}[t]
\centering
\caption{\textbf{Learned vs.\ fixed routing.} Macro and sound F1 ($\uparrow$) for learned and fixed routing at AVPick's thresholds, reported as mean $\pm$ standard deviation over three shared seeds. Params denotes the number of trainable head parameters. $\Delta$ denotes learned minus fixed.}
\label{tab:learned}
\fontsize{6.5}{7.5}\selectfont
\setlength{\tabcolsep}{1.7pt}
\begin{tabular}{@{}lccccc@{}}
\toprule
\multicolumn{1}{@{}c}{\multirow{2}{*}[-2pt]{Routing}} & \multirow{2}{*}[-2pt]{Params} & \multicolumn{2}{c}{SV-Internal} & \multicolumn{2}{c}{AudioSet-FrameGold} \\
\cmidrule(lr){3-4} \cmidrule(l){5-6}
 & & macro & sound & macro & sound \\
\midrule
Learned & 9.79M & 0.910\std{0.0010} & 0.835\std{0.0041} & 0.898\std{0.0002} & 0.838\std{0.0006} \\
Fixed (AVPick) & 9.27M & 0.910\std{0.0003} & 0.840\std{0.0026} & 0.900\std{0.0010} & 0.844\std{0.0021} \\
\midrule
\multicolumn{1}{@{}c}{$\Delta$} & $+$0.52M & $-$0.0004 & $-$0.0051 & $-$0.0015 & $-$0.0059 \\
\bottomrule
\end{tabular}
\end{table}

\begin{table}[t]
\centering
\caption{\textbf{Fine-grained routing.} Frame-level mAP ($\uparrow$) on the AudioSet Strong evaluation split. Leaf nodes comprise eligible leaf classes; tree nodes additionally include eligible parent classes (Appendix~J). $^{\dagger}$Oracle selects each class's higher-AP pathway using evaluation labels, providing an upper bound for class-wise selection between these two fixed detectors.}
\label{tab:finegrained}
\footnotesize
\setlength{\tabcolsep}{4pt}
\begin{tabular}{lcc}
\toprule
\multicolumn{1}{c}{\multirow{2}{*}[-2pt]{Route}} & \multicolumn{2}{c}{mAP ($\uparrow$)} \\
\cmidrule(l){2-3}
 & Leaf nodes & Tree nodes \\
\midrule
Audio $h_a$ & \cellcolor{secondbg}0.337 & \cellcolor{secondbg}0.323 \\
AV $h_{av}$ & 0.307 & 0.298 \\
\textbf{AVPick} & \cellcolor{bestbg}\textbf{0.353} & \cellcolor{bestbg}\textbf{0.340} \\
\midrule
Oracle$^{\dagger}$ & 0.359 & 0.346 \\
\bottomrule
\end{tabular}
\end{table}

\paragraph{Fine-grained routing.}
\label{sec:exp:finegrained}

On AudioSet Strong~\cite{hershey2021strong}, we train two detectors using the single-head Conformer architecture of the single-route configurations in Table~\ref{tab:deltav}. The two detectors read $h_a$ and $h_{av}$, respectively, and use the same head initialization and data order. Each head predicts all $347$ classes retained by the label filtering rules used to construct AudioSet-FrameGold (Appendix~B). To avoid threshold selection, we evaluate each class using frame-level average precision (AP). We define the visual contribution for class $c$ as
\begin{equation}
\Delta_{\mathrm{AP}}(c) = \mathrm{AP}_{h_{av}}(c) - \mathrm{AP}_{h_a}(c),
\label{eq:deltaap}
\end{equation}
where $\mathrm{AP}_{h_{av}}(c)$ and $\mathrm{AP}_{h_a}(c)$ denote the frame-level AP scores for class $c$ when its head reads $h_{av}$ and $h_a$, respectively. For the routing analysis, we focus on $154$ leaf classes with sufficient positive examples in both the development and evaluation splits, and additionally evaluate a broader set that includes eligible parent classes. Table~\ref{tab:finegrained} reports mean AP (mAP) over each set. Data splits, selection criteria, and additional results are provided in Appendix~J. The results show that AVPick achieves the highest non-oracle mAP on the leaf set, exceeding the audio-only and audio-visual baselines by $1.6$ and $4.6$ mAP points, respectively. AVPick reaches $98.3\%$ of the oracle mAP, where the oracle selects each class's higher-AP pathway using evaluation labels. The gain over the better single pathway remains $1.7$ mAP points when eligible parent classes are included. These results show that class-specific pathway selection improves fine-grained event detection over using a single pathway for all classes.

\subsection{Scaling to the AudioSet Strong Ontology}
\label{sec:exp:as447}

\begin{table}[t]
\centering
\caption{\textbf{Scaling to the AudioSet Strong ontology.} Performance ($\uparrow$) on the AudioSet Strong evaluation subset under the PretrainedSED protocol~\cite{schmid2025pretrainedsed}. Group columns report PSDS1 for speech (sp.), vocals (voc.), instruments (ins.), and sound (snd.).}
\label{tab:as447}
\footnotesize
\setlength{\tabcolsep}{1.5pt}
\begin{tabular}{lccccccc}
\toprule
 & \multicolumn{3}{c}{All classes} & \multicolumn{4}{c}{PSDS1 per group} \\
\cmidrule(lr){2-4} \cmidrule(lr){5-8}
System & PSDS1 & PSDS1$_{\alpha}$ & pAUROC & sp. & voc. & ins. & snd. \\
\midrule
ATST-F$_{\text{strong}}$~\cite{schmid2025pretrainedsed} & \cellcolor{secondbg}0.466 & \cellcolor{secondbg}0.229 & \cellcolor{secondbg}0.856 & \cellcolor{secondbg}0.433 & \cellcolor{secondbg}0.663 & 0.585 & \cellcolor{bestbg}\textbf{0.457} \\
BEATs$_{\text{strong}}$~\cite{schmid2025pretrainedsed}  & 0.463 & 0.223 & 0.853 & 0.417 & \cellcolor{bestbg}\textbf{0.668} & \cellcolor{secondbg}0.601 & 0.454 \\
\textbf{AVPick-Fine}       & \cellcolor{bestbg}\textbf{0.467} & \cellcolor{bestbg}\textbf{0.231} & \cellcolor{bestbg}\textbf{0.861} & \cellcolor{bestbg}\textbf{0.437} & 0.650 & \cellcolor{bestbg}\textbf{0.617} & \cellcolor{bestbg}\textbf{0.457} \\
\bottomrule
\end{tabular}
\end{table}

To assess AVPick beyond four-class pre-screening, we examine whether its two-head architecture can support fine-grained sound event detection and how it performs against dedicated detectors. We propose AVPick-Fine, which expands AVPick's two heads to the $447$ classes of AudioSet Strong~\cite{hershey2021strong} and retains the original class-conditional pathways. The $30$ classes under speech, vocals, and instruments are read from $h_{av}$, and the $417$ under sound from $h_a$. Each fine-grained output starts as a copy of its coarse class's output, and the backbone stays frozen. We train on the AudioSet Strong training clips that have video. Following PretrainedSED~\cite{schmid2025pretrainedsed}, we distill from its released ensemble teacher logits, the same targets on which ATST-F$_{\text{strong}}$ and BEATs$_{\text{strong}}$ were trained, and we widen most heads with a recurrent branch.

All three systems are evaluated on the same subset of the official AudioSet Strong evaluation split under the PretrainedSED protocol~\cite{schmid2025pretrainedsed}. We report PSDS1~\cite{bilen2020psds}, PSDS1$_{\alpha}$, and segment-based partial AUROC (pAUROC). PSDS1 omits the cross-class variance penalty, and PSDS1$_{\alpha}$ includes it. AVPick-Fine achieves the best performance on PSDS1, PSDS1$_{\alpha}$, and pAUROC among the evaluated systems (Table~\ref{tab:as447}). It also leads on the speech and instrument groups and matches ATST-F$_{\text{strong}}$ on sound. It uses an ensemble of distilled heads sharing one frozen backbone, whereas the baselines are single models. Training and evaluation details are provided in Appendix~K. These results support extending AVPick's design to fine-grained sound event detection.

\section{Conclusion}
\label{sec:conclusion}

We investigated which sounds should be seen. In our pre-screening task, visual fusion improves the detection of speech, vocals, and instruments, whereas audio-only features perform better for environmental sound overall. Further analysis shows that visual fusion increases false positives when environmental sound sources are off-screen. These findings motivate AVPick, a class-conditional audio-visual pre-screening model that produces frame-level multi-label predictions. AVPick achieves the best overall performance among the evaluated systems across the test sets and remains robust to threshold selection. The same architecture can also extend to fine-grained sound event detection and achieve strong performance. We release the human-annotated AudioSet-FrameGold dataset to support reproducible evaluation.

\clearpage
\section*{LLM Usage Statement}
We used OpenAI ChatGPT in two ways. First, we gave major parts of the manuscript to ChatGPT to obtain reviewer-style feedback. Second, we used it to edit and refine text written by the authors, including language, grammar, and sentence structure. LLMs were not used for research ideation, method design, experiments, or generating results. All content, including every scientific claim, number, and citation, was written or checked by the authors, who take full responsibility for it.

{
    \small
    \bibliographystyle{ieeenat_fullname}
    \bibliography{references}
}

\end{document}